\documentclass[11pt,a4paper]{article}

\usepackage[margin=1.1in]{geometry}
\usepackage{setspace}
\usepackage{amsmath,amssymb,amsthm,mathtools}
\usepackage{booktabs,array,tabularx,enumitem,multirow}
\usepackage[linesnumbered,ruled,vlined]{algorithm2e}
\usepackage{thm-restate}

\makeatletter
\@ifundefined{newcounteralias}{}{%
  \renewcommand\thmt@autorefsetup{%
    \@xa\def\csname\thmt@envname autorefname\@xa\endcsname
      \@xa{\thmt@thmname}%
  }%
}
\makeatother
\usepackage[authoryear,round]{natbib}
\setcitestyle{square}
\usepackage{xcolor}
\usepackage{marvosym}
\usepackage[pagebackref=true,colorlinks=true]{hyperref}
\usepackage{orcidlink}
\hypersetup{
  linkcolor=blue,
  citecolor=blue,
  urlcolor=blue,
  pdftitle={Subsidized Fair Division with Market Values},
  pdfauthor={Prajakta Nimbhorkar, Keshav Ranjan, Mohammad Azharuddin Sanpui}
}
\renewcommand*{\backref}[1]{}
\renewcommand*{\backrefalt}[4]{%
  \ifcase #1\relax
    \textcolor{blue}{(Not cited.)}%
  \or
    \textcolor{blue}{(Cited on page~#2)}%
  \else
    \textcolor{blue}{(Cited on pages~#2)}%
  \fi}

\theoremstyle{plain}
\newtheorem{theorem}{Theorem}
\newtheorem{lemma}[theorem]{Lemma}
\newtheorem{proposition}[theorem]{Proposition}
\newtheorem{claim}[theorem]{Claim}

\theoremstyle{definition}
\newtheorem{definition}[theorem]{Definition}

\theoremstyle{plain}
\newtheorem{remark}[theorem]{Remark}

\usepackage[capitalize,nameinlink,noabbrev]{cleveref}
\crefalias{subsection}{section}
\crefname{observation}{observation}{observations}
\Crefname{observation}{Observation}{Observations}
\newcommand{\emailicon}[1]{\href{mailto:#1}{\textcolor{black}{\Letter}}}

\title{Subsidized Fair Division with Market Values}
\author{%
  \small
  \begin{tabular}{@{}c@{\qquad}c@{}}
    \textbf{Keshav Ranjan}%
    \thanks{Equal contribution}\,%
    \emailicon{ranjankeshav08@gmail.com}\,%
    \orcidlink{0000-0002-4207-9330}
    &
    \textbf{Mohammad Azharuddin Sanpui}%
    \footnotemark[1]\,%
    \emailicon{azharuddinsanpui123@gmail.com}\,%
    \orcidlink{0000-0001-5030-9645}
    \\[2pt]
    Chennai Mathematical Institute & Indian Institute of Technology \\
    Chennai & Kharagpur \\[8pt]
    \multicolumn{2}{@{}c@{}}{%
      \textbf{Prajakta Nimbhorkar}\,%
      \emailicon{prajakta@cmi.ac.in}\,%
      \orcidlink{0000-0002-7601-9555}%
    } \\[2pt]
    \multicolumn{2}{@{}c@{}}{Chennai Mathematical Institute} \\
    \multicolumn{2}{@{}c@{}}{Chennai}
  \end{tabular}%
}
\date{}

\begin{document}
\maketitle

\begin{abstract}
Simultaneously fair allocations when agents have subjective valuations, as well as each good has a separate market value, identical across all agents, have been studied by Barman, Ebadian, Latifian, and Shah (AAAI 2025). 
We introduce monetary payments (i.e. subsidies) into their model and call it the \emph{subsidized fair division with market values (SFDM)} problem, where the goal is to get a simultaneously envy-free allocation by offering monetary payments, referred to as an {\em envy-freeable} allocation. 
We show that an envy-freeable allocation always exists and can be computed in polynomial time in the SFDM model. When the instance consists of two agents or subjective bivalued goods, we show that the instance always admits a {\em simultaneous EF1} allocation, which is also envy-freeable. We also show that such an allocation may not exist for three agents. 
We further consider envy-freeable allocations in the cases of unit market values, and binary market values. 

When the market values are replaced by agents' subjective values, we show that an envy-freeable allocation may not exist in the resulting {\em multi-dimensional valuations} setting.  
Thus, our work establishes tight conditions under which multi-dimensional envy-freeness can be achieved through monetary payments. We also consider the notion of proportionality under market values and monetary payments.
\end{abstract}

\section{Introduction}
The problem of allocating resources fairly among agents is a central topic in economics, computer science, and multi-agent systems~\citep{brams1996fair,amanatidis2023fair}. A particularly appealing notion of fairness is \emph{envy-freeness} (EF)~\citep{foley1967resource,varian1974equity,stromquist1980cut,brams1996fair,aziz2016discrete}, which requires that no agent prefers another agent's allocated bundle to her own. For indivisible goods, however, envy-free allocations need not exist. Consider, for example, a single good positively valued by two agents. We focus on two of the prominent approaches considered in the literature to address this issue. The first relaxes the fairness requirement, for example, to \emph{envy-freeness up to one good} (EF1)~\citep{lipton2004approximately,budish2011combinatorial} or \emph{envy-freeness up to any good} (EFX)~\citep{caragiannis2019unreasonable}. The second introduces monetary subsidies to eliminate envy. In this second framework, known as \emph{fair division with subsidy}, \citet{halpern2019fair} characterized  \emph{envy-freeable} allocations, namely those that admit such subsidies, and studied the amount of compensation required. Subsequent work has established tight subsidy bounds for additive valuations and improved bounds for more general valuations~\citep{brustle2020one,KAWASE2025104406}.

In many applications, however, goods are evaluated along several dimensions. For example, a server may be assessed in terms of its processing capacity, memory, and storage. Similarly, an inherited asset has both a market price and a subjective value to each heir. Fairness with respect to a single aggregate score need not ensure fairness in each dimension. In the multidimensional setting of cluster scheduling, \citet{ghodsi2011dominant} show that equalizing \emph{aggregate} resource shares can lead to unfair outcomes, with one of two users receiving less than half of the available resources in \emph{every dimension}. Such concerns have motivated the study of \emph{simultaneous} fairness, requiring the \emph{same} allocation to be fair across multiple valuation dimensions~\citep{Bu2024fair,kawase2025simultaneously}. In particular, \citet{kawase2025simultaneously} distinguish two cases depending on whether the goods removed to eliminate envy may differ across dimensions or must be the same in every dimension. An important special case has two dimensions, with one representing a common \emph{market valuation} shared by all agents~\citep{Barman2025FairDW}. These works consider fairness without monetary compensation and focus on relaxed guarantees such as EF1.

In this paper, we bring these two lines of work together by studying subsidies in the multidimensional setting. Just as fairness may be required separately in each dimension, compensation may also be specific to a dimension. For example, in Belgium, a single employee benefit card can support multiple types of vouchers, each with a separate balance and restrictions on its use~\citep{adyen,monizze}. For instance, Elia, a Belgian electricity transmission system operator, offers meal vouchers, eco-vouchers, and sport and culture vouchers as part of its employee compensation package~\citep{elia}. Similarly, in India, employers can provide separate monetary allowances for meals, fuel, and telecommunication services, among others, through a single benefit card~\citep{pluxee}.

Although these allowances are expressed in monetary units, a shortfall in one dimension cannot necessarily be compensated for by an additional allowance in another. For example, additional vouchers for cultural activities cannot make up for a shortfall in meal benefits. A similar situation arises in cluster scheduling, where a user may be compensated with additional CPU time or memory, depending on the resource in which she faces a shortfall. In each of these examples, compensation contributes to utility only in the dimension in which it can be used, while all payments contribute to the total cost incurred by the allocator.

Motivated by these considerations, we introduce the \emph{multidimensional subsidized fair division} (MDSFD) model, in which agents have nonnegative additive valuations in each dimension, and a single allocation of goods is evaluated across all dimensions. We allow nonnegative, \emph{dimension-specific subsidies}, where a payment assigned to one dimension contributes only to utility in that dimension. The total subsidy is the sum of all payments across all agents and dimensions. For a single dimension, MDSFD coincides with the model of \citet{halpern2019fair}. We ask:
\begin{quote}
\emph{When can subsidies achieve exact envy-freeness simultaneously
across all dimensions, and how much subsidy is required?}
\end{quote}

We call an allocation \emph{simultaneously envy-freeable} (sEF-able) if suitable subsidies eliminate envy in every dimension. If we sum each agent's valuations across dimensions and assess envy-freeness using these totals and a single subsidy per agent, we recover the standard one-dimensional model, in which an envy-freeable allocation always exists~\citep{halpern2019fair}. Summing the envy-freeness inequalities also shows that every sEF-able allocation is envy-freeable in aggregate.

The converse can fail because the \emph{same} allocation must be envy-freeable in every dimension, and these requirements can conflict. Consider a single good that agent~$1$ values at $3$ in the first dimension and $4$ in the second, while agent~$2$ values it at $4$ and $3$, respectively. Both agents value the good at $7$ in aggregate, so giving it to either agent and paying the other $7$ eliminates envy in aggregate. In each dimension, the subsidy advantage of the agent without the good must be at least her own value for the good and at most the recipient's value. Thus, envy-freeability requires giving the good to agent~$2$ in the first dimension and to agent~$1$ in the second. Since the good must have a single recipient, an sEF-able allocation can fail to exist even with two agents, two dimensions, and a single good.

This conflict motivates considering settings in which all agents share a common valuation in one dimension. For example, when dividing an inheritance, heirs may attach different sentimental values to family items, while the estate is assessed using market prices. Similar considerations arise in divorce settlements and the liquidation of company assets~\citep{DallAglio2019FairDO,Barman2025FairDW}. Subjective fairness reflects the agents' personal preferences, while market fairness provides a common basis for comparing the economic values of their shares. We therefore consider \emph{subsidized fair division with market values} (SFDM), where one dimension records subjective valuations and the other is a common market valuation. Without subsidies, SFDM coincides with the market-value model of \citet{Barman2025FairDW} and with the special case of \citet{Bu2024fair} in which the allocator's valuation is identical across all agents. In this setting, we show that an sEF-able allocation always exists. 

In the standard one-dimensional model with additive valuations, there always exists an allocation that is both EF1 and envy-freeable~\citep{brustle2020one}. The EF1 guarantee limits envy in the allocation of goods before subsidies are added. This matters when monetary compensation cannot fully make up for a shortfall in essential goods such as food, housing, or clothing. We ask whether SFDM likewise admits an allocation that is both sEF-able and simultaneously EF1 (sEF1), meaning EF1 in every dimension. We show that such an allocation need not exist and identify positive and negative cases for the same. We also derive subsidy bounds for simultaneous envy-freeness and proportionality.

\subsection{Our Contribution}

Applying the envy-freeability characterization of \citet{halpern2019fair} separately in each dimension, we first show that an allocation is sEF-able if and only if the envy graph in each dimension has no positive-weight cycle. Equivalently, in each dimension, the allocation maximizes utilitarian welfare over all reassignments of its bundles to the agents (Theorem~\ref{thm:general-char}).

We summarize our results below. All our algorithms run in polynomial time, and subsidy bounds refer to the total payments across all agents and dimensions.

\begin{itemize}
    \item \textbf{Nonexistence in the general setting.} An sEF-able allocation need not exist in MDSFD, even with two agents, two dimensions, and one good (Theorem~\ref{thm:impossibility}).

    \item \textbf{sEF-able allocations in SFDM.} Every SFDM instance admits an sEF-able allocation. When all item values lie in $[0,1]$, we obtain a subsidy bound that is quadratic in the number of agents, and an improved bound when the number of goods is small (Theorem~\ref{thm:market-existence}). 

    \item \textbf{Compatibility with EF1 in SFDM.} 
    \begin{itemize}
        \item For two agents, an allocation that is both sEF1 and sEF-able always exists (Theorem~\ref{thm:two-agent-marketVal-efable}).

        \item For three agents, these requirements can conflict even with four goods (Theorem~\ref{thm:three-agent-market-impossibility}).

        \item For any number of agents, both requirements are achievable when subjective item values belong to a common two-element set, even with arbitrary nonnegative market values. We also bound the subsidy for our allocation. The bound improves when the number of goods is divisible by the number of agents, and both bounds are tight for two agents (Theorem~\ref{thm:bivalued}
        and Proposition~\ref{prop:bivalued-subsidy}).
    \end{itemize}

    \item \textbf{Unit and binary market values.} Suppose subjective item values lie in $[0,1]$.  When every good has market value $1$, we find an sEF1 allocation for which a total subsidy of at most $2(n-1)$ eliminates envy in both dimensions. This bound is tight even without the sEF1 requirement (Proposition~\ref{prop:sPROPUnitMV}). For binary market values, we obtain an allocation with a total subsidy at most $3(n-1)$ to eliminate envy in both dimensions while guaranteeing market EF1 and subjective envy-freeness up to two goods (EF2) (Proposition~\ref{prop:binaryMV-naive}).

    \item \textbf{Simultaneous proportionality.} Every complete allocation can be made proportional in every dimension, with payments equal to the amount by which the value of the agent's bundle falls below her proportional share in that dimension; these payments are minimum  (Proposition~\ref{prop:prop-direct}). In SFDM with all item values in $[0,1]$, we obtain total subsidy at most $(n-1)/2 + n/4$ for unit market values and $(n-1) + n/4$ for general market values (Theorems~\ref{thm:prop-unit} and~\ref{thm:prop-general}).    
\end{itemize}

\subsection{Related Work}

\noindent\textbf{Fair division with subsidy.} The allocation of indivisible objects together with money has a long tradition in economics, predominantly in the unit-demand setting~\citep{maskin1987fair,alkan1991fair,klijn2000algorithm}, which includes the rent division problem~\citep{su1999rental}; \citet{bogomolnaia2025money} compare division rules based on cash transfers. \citet{halpern2019fair} characterized envy-freeable allocations and studied the minimum subsidy required to eliminate envy. For additive item values in $[0,1]$, \citet{brustle2020one} established the tight total subsidy bound of $n-1$ using iterated maximum-weight matchings. For monotone valuations, \citet{KAWASE2025104406} showed that every EF1 allocation can be converted into an envy-free outcome with total subsidy at most $n(n-1)/2$. \citet{lu2026optimal} extended the $n-1$ subsidy bound to mixed goods and chores. For proportionality, \citet{wu2023one} proved that a total subsidy of $n/4$ suffices, which is tight for even $n$. These results consider a single valuation dimension, whereas we require the same allocation to satisfy fairness across multiple dimensions.

\noindent\textbf{Simultaneous fairness and efficiency.}  \citet{Bu2024fair} studied allocations that are fair with respect to both the agents' and the allocator's valuation profiles. They defined doubly EF$c$ and doubly PROP$c$, under which the removed goods may differ between the two profiles, and showed that doubly EF1 allocations exist for two agents but need not exist for three valuation profiles. \citet{kawase2025simultaneously} generalized this model to $\ell$ dimensions, referring to the doubly notions as weak sEF$c$, and introduced strong sEF$c$, which requires a common set of removed goods for all dimensions. In subsequent work, \citet{kawase2026efficient} studied simultaneous efficiency in the same model; an allocation maximizing utilitarian welfare in every dimension need not exist, but whenever it does, it is sEF-able by Theorem~\ref{thm:general-char}. \citet{flammini2025social} combined fairness with a social-impact criterion, yielding another two-dimensional instance of this framework. The model is further connected to fair division among groups~\citep{manurangsi2017asymptotic,segalhalevi2019democratic,kyropoulou2020almost,segalhalevi2019families,golz2025couples}. When all groups have equal size, group EF$c$ coincides with weak sEF$c$, where the members of each group correspond to dimensions~\citep{kawase2025simultaneously}. All of these works consider allocation without monetary transfers, whereas we employ subsidies to achieve \emph{exact} envy-freeness in every dimension.

\noindent\textbf{Fair division with market values.} \citet{DallAglio2019FairDO} combined market values with subjective preferences to design division procedures for divisible goods, motivated by legal practice. \citet{Barman2025FairDW} introduced fair division with market values for indivisible goods, where, in addition to the agents' subjective valuations, each good has a market value common to all agents. Their model coincides with the special case of the model of \citet{Bu2024fair} in which the allocator's utility depends only on the goods, for which \citet{Bu2024fair} also provided a polynomial-time algorithm computing doubly EF1 allocations. \citet{bilo2024achieving} studied envy-free division in which some goods may be sold and the proceeds used to compensate envious agents. In the related model of \citet{feige2026selling}, goods may also be sold at their market prices and the proceeds divided among the agents. In our model, all goods are allocated to the agents, and we study when dimension-specific subsidies can eliminate envy.

\section{Preliminaries}
\label{sec:prelims}

We study the allocation of indivisible goods evaluated along multiple dimensions, allowing monetary subsidies in each dimension. We call this the \emph{multidimensional subsidized fair division} (MDSFD) problem. Throughout, valuations are nonnegative and additive, and $[t]=\{1,\ldots,t\}$ for every positive integer $t$.

\subsection{Problem Instance} 
An MDSFD instance is a tuple $\mathcal{I} = (N, M, L, (v_i)_{i \in N})$, where $N = [n]$ is the set of agents, $M = \{g_1, \dots, g_m\}$ is the set of indivisible goods, and $L = [\ell]$ is the set of dimensions. Each agent $i \in N$ has a valuation $v_i \colon M \to \mathbb{R}_{\ge 0}^{\ell}$. We write $v_{i,g,k} = v_i(g)_k$ for the value of good $g$ to agent $i$ in dimension $k$. By additivity, the value of a bundle $S \subseteq M$ in dimension $k$ is $v_i(S)_k = \sum_{g \in S} v_{i,g,k}$. A dimension $k\in L$ is \emph{common} if all agents value every good identically in that dimension; that is, $v_{i,g,k} = v_{j,g,k}$ for all $i, j \in N$ and $g \in M$.

An \emph{allocation} $A = (A_1, \dots, A_n)$ is a partition of $M$ into $n$ possibly empty bundles, with agent $i$ receiving $A_i$. Thus, every good is assigned to exactly one agent, and the same assignment is evaluated in all dimensions. Unless stated otherwise, allocations are complete. For $\ell=1$, the model reduces to standard fair division of indivisible goods with subsidies.

\subsection{Simultaneous Fairness}
\begin{definition}[sEF and sPROP]
An allocation $A$ is \emph{simultaneously envy-free} (sEF) if $v_i(A_i)_k \ge v_i(A_j)_k$ for all $i, j \in N$ and all $k \in L$. It is \emph{simultaneously proportional} (sPROP) if $v_i(A_i)_k \ge v_i(M)_k / n$ for all $i \in N$ and all $k \in L$.
\end{definition}

Neither sEF nor sPROP is guaranteed for indivisible goods, even when $\ell = 1$. Following \citet{kawase2025simultaneously}, we consider relaxations that allow the hypothetical removal or addition of a bounded number of goods. In the weak variants, the witnessing set may depend on the dimension; in the strong variants, the same set must work in every dimension.

\begin{definition}[Weak and strong sEF$c$~\cite{Bu2024fair,kawase2025simultaneously}]\label{def:sEFc}
Let $c \ge 0$ be an integer. An allocation $A$ is \emph{weak sEF$c$} if, for all $i, j \in N$ and all $k \in L$, there exists $X \subseteq A_j$ with $|X| \le c$ such that $v_i(A_i)_k \ge v_i(A_j \setminus X)_k$. It is \emph{strong sEF$c$} if, for all $i, j \in N$, there exists a single set $X \subseteq A_j$ with $|X| \le c$ such that $v_i(A_i)_k \ge v_i(A_j \setminus X)_k$ for every $k \in L$.
\end{definition}

By definition, strong sEF$c$ implies weak sEF$c$. Since valuations are additive and non-negative, weak sEF$c$ implies strong sEF$(\ell c)$~\cite{kawase2025simultaneously}. For $c = 0$, both variants coincide with sEF. For $\ell = 1$, it reduces to the standard notions of EF$c$~\cite{lipton2004approximately,budish2011combinatorial,conitzer2017fair}. In particular, an allocation is weak sEF1 if and only if it is EF1 in each dimension. For simplicity, we write sEF$c$ for weak sEF$c$, and refer to the strong variant as strong sEF$c$.

\subsection{ Payments and Fairness with Subsidy}\label{pay-Fair}
Since envy-free allocations need not exist for indivisible goods, we follow \citet{halpern2019fair} and allow monetary subsidies to compensate envious agents. Because envy may arise in different dimensions, subsidies are given separately in each dimension. A subsidy assigned to one dimension contributes only to utility in that dimension.

\begin{definition}[Payments and subsidized allocation]\label{def:payment}
A \emph{payment matrix} is a matrix $P = (p_{i,k})_{i \in N,\, k \in L} \in \mathbb{R}_{\ge 0}^{N \times L}$, where $p_{i,k}$ is the subsidy paid to agent $i$ in dimension $k$. A \emph{subsidized allocation} is a pair $(A,P)$ of an allocation $A$ and a payment matrix $P$, under which the utility of agent $i$ in dimension $k$ is $v_i(A_i)_k + p_{i,k}$. The \emph{total subsidy} of $P$ is $\operatorname{sub}(P) = \sum_{i \in N} \sum_{k \in L} p_{i,k}$. 
\end{definition}

\begin{definition}[sEF-able and sPROP-able]\label{def:sEF-sub}
A subsidized allocation $(A,P)$ is \emph{simultaneously envy-free} (sEF) if, for all $i, j \in N$ and all $k \in L$, $v_i(A_i)_k + p_{i,k} \;\ge\; v_i(A_j)_k + p_{j,k}$, and \emph{simultaneously proportional} (sPROP) if $v_i(A_i)_k + p_{i,k} \ge v_i(M)_k / n$ for all $i \in N$ and all $k \in L$. An allocation $A$ is \emph{sEF-able} (resp.\ \emph{sPROP-able}) if there exists a payment matrix $P$ such that $(A,P)$ is sEF (resp.\ sPROP).
\end{definition}
For $\ell = 1$, an allocation is sEF-able if and only if it is \emph{envy-freeable} in the classical sense~\cite{halpern2020fair}.

\subsection{Subsidized Fair Division with Market Values}

\begin{definition}[SFDM]\label{def:market}
An MDSFD instance with $\ell=2$ is called a \emph{subsidized fair division with market values} (SFDM) instance if the second dimension valuations are common to all agents. The first dimension represents the agents' \emph{subjective} valuations, which may differ across agents. We use $v_i$ for agent $i$'s subjective valuation and $c$ for the common market valuation, so that $v_{i,g,1} = v_i(g)$, and $v_{i,g,2} = c(g)$ for all $i \in N$ and $g \in M$.
\end{definition}

Without subsidies, SFDM coincides with the market-value model of \citet{Barman2025FairDW} and with the setting studied in Theorem~1 of \citet{Bu2024fair}, where the allocator's valuations are identical across agents.\footnote{\citet{Bu2024fair} write $v_i$ and $u_i$ for the agents' and the allocator's valuations, and \citet{Barman2025FairDW} write $u_i$ and $v$ for the subjective and market valuations; we use $v_i$ and $c$.} 
In this setting, weak sEF1~\cite{kawase2025simultaneously} and doubly EF1~\cite{Bu2024fair} are equivalent: both require EF1 with respect to the subjective valuations $(v_i)_{i\in N}$ and the common market valuation $c$~\cite{Barman2025FairDW}. Such an allocation always exists and can be computed in polynomial time~\cite{Bu2024fair,Barman2025FairDW}.

\subsection{Envy Graphs and Envy-Freeability}

A \emph{partial allocation} consists of pairwise disjoint bundles whose union may be a proper subset of $M$.

\begin{definition}[Envy graph and strict envy graph]\label{def:envy-graph-etc}
For a partial allocation $A$, $G_A$ denotes the complete bi-directed subjective envy graph with weights $w_A(i,j) = v_i(A_j)-v_i(A_i)$. The {\em strict envy graph} $H_A$ is a graph that contains an arc $i\to j$ if and only if $w_A(i,j)>0$. For an allocation $A$ and a dimension $k \in L$, the \emph{dimension-$k$ envy graph} $G_A^k$ is the complete weighted directed graph on $N$, with edge weights $w_A^k(i,j) = v_i(A_j)_k - v_i(A_i)_k$.
\end{definition}

 In particular, $w_A^k(i,i) = 0$. The weight of a path or cycle is the sum of its edge weights. If $G_A^k$ has no positive-weight cycle, let $\lambda_A^k(i,j)$ denote the maximum weight of a directed path from $i$ to $j$. We define the \emph{envy depth} of agent $i$ in dimension $k$ as $\lambda_A^k(i) = \max_{j \in N} \lambda_A^k(i,j)$, where the trivial path from $i$ to itself has a weight of $0$; hence, $\lambda_A^k(i) \ge 0$. 

For a fixed allocation, the subsidy constraints in different dimensions involve disjoint sets of payment variables. Thus, an allocation is sEF-able if and only if it is envy-freeable separately in each dimension. We emphasize that the allocation itself must be the same across all dimensions.
The characterization of \citet{halpern2019fair} extends directly to our setting by applying it separately in each dimension.

\begin{theorem}[Envy-freeability characterization]\label{thm:general-char}
For every allocation $A$, the following statements are equivalent:
\begin{enumerate}[label=(\roman*)]
    \item \label{EFChar1} $A$ is sEF-able.
    \item \label{EFChar2} For every $k\in L$, the graph $G_A^k$ has no positive-weight cycle.
    \item \label{EFChar3} In each dimension, $A$ maximizes utilitarian welfare among all reassignments of its bundles; that is, for every $k\in L$ and every permutation $\sigma$ of $N$,
    \[
    \sum_{i \in N} v_i(A_i)_k \ge \sum_{i \in N} v_i(A_{\sigma(i)})_k.
    \]
\end{enumerate}
\end{theorem}

\begin{proof}
Since an allocation is sEF-able if and only if it is envy-freeable separately in each dimension, it suffices to apply the single-dimensional arguments of \citet{halpern2019fair} separately in each dimension. 

\emph{(i) $\Rightarrow$ (ii).} Let $P$ be the payment matrix such that $(A,P)$ is sEF. Then, for each dimension $k$ and $i,j \in N$, we have $p_{i,k} - p_{j,k} \ge w_A^k(i,j)$. Summing this inequality over the edges of any directed cycle $C$ in $G_A^k$, the left-hand side telescopes to $0$, which yields $w_A^k(C) \le 0$. 

\emph{(ii) $\Rightarrow$ (i).} Set $p_{i,k} = \lambda_A^k(i) \ge 0$ for each $i\in N$ and $k \in L$. Prepending edge $(i,j)$ to a maximum-weight path starting at $j$ gives a walk starting at $i$ of weight $w_A^k(i,j) + \lambda_A^k(j)$. Since $G_A^k$ has no positive-weight cycle, this weight is at most $\lambda_A^k(i)$, and hence $v_i(A_i)_k + p_{i,k} \ge v_i(A_j)_k + p_{j,k}$. Thus, $(A,P)$ is sEF. 

\emph{(ii) $\Leftrightarrow$ (iii).} Fix a dimension $k$. For any permutation $\sigma$ of $N$, consider the edges $i$ to $\sigma(i)$ in $G_A^k$. Since each vertex has exactly one outgoing edge and exactly one incoming edge, the graph decomposes into disjoint cycles. The change in utilitarian welfare under this reassignment is
\[
\sum_{i \in N} v_i(A_{\sigma(i)})_k - \sum_{i \in N} v_i(A_i)_k \;=\; \sum_{i \in N} w_A^k\bigl(i, \sigma(i)\bigr),
\]
which equals the total weight of these cycles in $G_A^k$. If $G_A^k$ has no positive-weight cycle, this welfare change is non-positive for every permutation $\sigma$. Hence, no reassignment of the bundles increases welfare in dimension $k$. Conversely, if $G_A^k$ contains a positive-weight cycle $C = (i_1, \dots, i_r, i_1)$, then the permutation that maps $i_t \mapsto i_{t+1}$ along $C$ (with $i_{r+1} = i_1$) and fixes all other agents strictly increases welfare in dimension $k$.
\end{proof}

The cycle condition is useful for structural arguments and subsidy bounds, whereas the welfare condition is useful for existence and impossibility arguments.

For an sEF-able allocation $A$, the payment matrix $P^\ast =(p^\ast_{i,k})$ given by $p^\ast_{i,k} =\lambda_A^k(i)$ is componentwise minimum. Indeed, for any payment matrix $P$ such that $(A, P)$ is sEF, summing the payment inequalities along a directed path from $i$ to $j$ in $G_A^k$ shows that $p_{i, k}$ is at least the weight of the path plus $p_{j, k}$. Since $p_{j, k}\ge 0$, taking the maximum over all paths starting at $i$ gives $p_{i, k} \ge \lambda_A^k(i)$. Consequently, the minimum total subsidy is $\operatorname{sub}(P^\ast)= \sum_{k\in L}\sum_{i\in N} \lambda_A^k(i)$.

\section{Non-Existence in the MDSFD Model}\label{sub:RoleMarketValues}
Although subsidies are dimension-specific, finding an sEF-able allocation requires a single allocation that is envy-freeable separately in each dimension. These requirements may conflict even in the smallest nontrivial instances.

\begin{theorem}\label{thm:impossibility}
An MDSFD instance need not admit an sEF-able allocation, even with two agents, two dimensions, and a single good. 
\end{theorem}

\begin{proof}
Let $N = \{1,2\}$, $M = \{g\}$, and $L = \{1,2\}$, with valuations $(v_{1,g,1}, v_{1,g,2}) = (3,4)$ and $(v_{2,g,1}, v_{2,g,2}) = (4,3)$. 
By the welfare characterization in Theorem~\ref{thm:general-char}, envy-freeability in the first dimension requires assigning $g$ to agent $2$, whereas envy-freeability in the second requires assigning it to agent $1$. No allocation satisfies both requirements.
\end{proof}

In contrast, for SFDM, the common market valuation introduces no additional restriction on envy-freeability. For any allocation $A$, the edge $(i,j)$ in the market envy graph $G_A^2$ has weight $c(A_j) - c(A_i)$. These weights telescope along any directed cycle, so every cycle has weight zero. Hence, $A$ is sEF-able if and only if it is envy-freeable under the subjective valuations.

\begin{theorem}\label{thm:market-existence}
Every SFDM instance admits an sEF-able allocation that can be computed in polynomial time. If $v_i(g) \leq 1$ and $c(g) \leq 1$ for all $i\in N$ and $g\in M$, a simultaneously envy-free subsidized allocation $(A,P)$ with
\[
\operatorname{sub}(P) \leq (n-1)\left(1+ \min \left\{\Bigl\lceil \frac{m}{n}\Bigr\rceil, \ \ \frac{n}{2} \right\} \right)
\]
can be computed in polynomial time.
\end{theorem}

\begin{proof}
    Without normalization, assigning each good to an agent who values it most maximizes total subjective welfare; therefore, by Theorem~\ref{thm:general-char}, we have an envy-freeable allocation for subjective valuation. Since every allocation is market envy-freeable, this proves the existence. The allocation can be computed in polynomial time. 
    
    For normalized valuations, we give two constructions. In both, we use market subsidies $p_{i,2} = \max_{ j \in N} c(A_j) - c(A_i)$. These payments equalize the subsidized market bundle values, and at least one agent receives zero market subsidy.

    To get the first bound, we apply the iterated maximum-weight matching algorithm of \citet{brustle2020one} to the subjective valuations. It returns an envy-freeable allocation $A$, for the subjective valuation, with total subjective subsidy at most $n-1$ and balanced bundle sizes. Thus, $|A_i| \leq \lceil m/n \rceil$ for every agent $i$. Since $0 \leq c(g) \leq 1$, the market bundle values differ by at most $\lceil m/n \rceil$. Therefore, the total market subsidy is at most $(n-1) \lceil m/n \rceil$, giving total subsidy at most 
    \[
    (n-1) \left(1 + \left\lceil \frac{m}{n} \right\rceil \right).
    \]

    To get the second bound, we use the algorithm of \citet{Bu2024fair} and compute a weak sEF1 allocation $X$. Since $X$ is EF1 for subjective valuations and $v_i(g) \leq 1$, we can apply Theorem~1 of \citet{KAWASE2025104406} to compute, in polynomial time, a reassignment $A$ of the bundles of $X$ that can be made envy-free for subjective valuations with a total subsidy of at most $n(n-1)/2$. Because market valuations are common, reassigning bundles preserves market EF1. Together with $c(g) \leq 1$, this implies that the total market subsidy is at most $n-1$. Therefore, the total subsidy is at most $\frac{n(n-1)}{2} + (n-1)$.

    Both constructions run in polynomial time. Choosing the construction with the smaller stated bound establishes the claimed subsidy bound.
\end{proof}

Our algorithms for finding sEF-able allocations with small subsidy start from weak sEF1 allocations. We do not use strong sEF1 allocations, since they may not exist even in SFDM: the instance of \citet{kawase2025simultaneously} with two identical agents and goods valued $(1,1)$, $(2,0)$, and $(0,2)$ is an SFDM instance with no strong sEF1 allocation.

\section{sEF1 and sEF-able Allocation in SFDM} \label{sec:EFable2agentsMV}
In this Section, we consider sEF1 and sEF-able allocations. In Section~\ref{sec:2agents}, we show that such an allocation always exists for two agents, and give a polynomial-time algorithm to compute the same. In Section~\ref{sec:3agentsMVimpos}, we show that an instance with even three agents may not admit such an allocation.

\subsection{Algorithm for Two Agents}\label{sec:2agents}

\begin{theorem}\label{thm:two-agent-marketVal-efable}
For an SFDM instance with two agents, an allocation that is both sEF1 and sEF-able can be computed in polynomial time.
\end{theorem}

Our algorithm is inspired by the algorithm of~\citet{Bu2024fair} that computes an sEF1 allocation. We briefly recall their procedure in the two-agent setting. If the number of goods is odd, add a dummy good of value zero in both dimensions. The goods are sorted in non-increasing order of market value and grouped into consecutive pairs in that order. Let $k = \lceil m/2 \rceil$ be the number of pairs. In each round, the agents choose their favorite remaining good from the current pair, following a topological ordering of the strict subjective envy graph $H_A$ at the beginning of the round. After each round, envy-cycle elimination is applied, if necessary. This procedure returns an sEF1 allocation, but it need not be envy-freeable under the subjective valuations. We show that one of the executions of the algorithm of \citet{Bu2024fair} always gives an sEF-able sEF1 allocation. 

Consider the subjective envy graph $G_A$ for a partial allocation $A = (A_1, A_2)$. The only nontrivial directed cycle in $G_A$ is $1 \to 2 \to 1$, whose weight is $W(A) = w_A(1, 2) + w_A(2, 1)$.  By Theorem~\ref{thm:general-char}, $A$ is envy-freeable under the subjective valuations if and only if $W(A) \leq 0$. We call $A$ an \emph{envy-free state} if neither agent envies the other; equivalently, both subjective envy-edge weights are non-positive. The empty allocation is envy-free. 

At an envy-free state, either agent may choose first. If an execution ends at an allocation $A$ with $W(A)>0$, we restore its last envy-free state, reverse the next round's order, and rerun the remaining rounds. Our key observation is that the modified execution either yields an sEF-able allocation or encounters a strictly later envy-free state. Thus, whenever another switch is needed, its position is strictly later than the previous one. Consequently, the number of switches is at most the number of rounds, and the procedure terminates in polynomial time with an sEF-able allocation.  Algorithm~\ref{alg:two-agent-switching} implements this procedure, using $(1,2)$ at envy-free states unless a switch prescribes the opposite order.

\begin{algorithm}[t]
\caption{sEF1 and sEF-able allocation for two agents}
\label{alg:two-agent-switching}
\DontPrintSemicolon
\KwIn{Goods $M$; subjective and market valuations $v_1,v_2,c$}
Add a dummy good of value zero in both dimensions if $m$ is odd\;

Sort the goods by non-increasing market value and partition them into consecutive pairs $M_1, \ldots, M_k$\;

Initialize $A_1, A_2 \leftarrow \emptyset$, $r \leftarrow 1$, and $\pi \leftarrow(1,2)$\;

\While{true}{
    \While{$r\leq k$}{
        \eIf{$A$ is envy-free}{
            Store a copy $(B,t,\rho) \leftarrow (A,r,\pi)$\;
        }{
           Set $\pi$ to the unique topological ordering of $H_A$\; 
        }
        Agents, in order $\pi$, choose their favorite remaining good from $M_r$\;

        \If{both agents strictly envy each other}{
            Exchange $A_1$ and $A_2$\;
        }
        $r \leftarrow r+1, \pi \leftarrow (1,2)$\;
    }

    \If{$W(A) \leq 0$}{
        Remove the dummy good, if any, and
        \Return $A$\;
    }
    Restore $A \leftarrow B$ and $r \leftarrow t$, and set $\pi$ to the reverse of $\rho$\;
}
\end{algorithm}

For the analysis, consider two executions $E$ and $\bar{E}$ starting from the same envy-free state immediately before some round $r_0$. They use opposite priority orders in round $r_0$ and follow the usual rule thereafter. Compare them up to the first completed round after which either of the executions reaches another envy-free state. If neither execution reaches another envy-free state, compare them up to the final round. We call this interval a \emph{parallel phase}. With a slight abuse of notation, we also use $E$ and $\bar{E}$ to denote the current partial allocations in the respective executions.

\begin{lemma}\label{lem:invariants2agents}
Suppose that $E$ and $\bar{E}$ start from the same envy-free state immediately before some round $r_0$ and use opposite priority orders
in round $r_0$. After every completed round of the resulting parallel phase, including cycle elimination if necessary, the following inequalities hold:
\begin{align}
    w_E(1,2) + w_{\bar{E}} (1,2) & \leq 0, \label{eq:I1}\\
    w_E(2,1) + w_{\bar{E}}(2,1) & \leq 0.\label{eq:I2}
\end{align}
If the phase continues to another round, the two executions have opposite envy directions and therefore use opposite topological orders in that round.
\end{lemma}

\begin{proof}
    We proceed by induction over the completed rounds of the parallel phase. 
    
    \noindent\textit{Base case: round $r_0$.} Let $A$ be the envy-free state immediately before round $r_0$. Since both executions start from $A$, we have $w_E(i,j) + w_{\bar{E}}(i,j) = 2 w_A(i,j) \leq 0$ for $(i,j)\in\{(1,2),(2,1)\}$. The two executions use opposite priority orders in round $r_0$ by construction. Let the goods allocated in this round be $g$ and $h$. There are two possibilities.

    If the assignments coincide, suppose without loss of generality that both executions give $g$ to agent $1$ and $h$ to agent $2$. Agent $1$ chooses first in one execution, while agent $2$ chooses first in the other. Hence, $v_1(g) \geq v_1(h)$, and $v_2(h) \geq v_2(g)$. Thus, allocating this pair adds a non-positive amount to each envy-edge weight in each execution, preserving both inequalities.

    If the assignments are opposite, suppose that $E$ gives $g$ to agent $1$ and $h$ to agent $2$, while $\bar{E}$ gives $h$ to agent $1$ and $g$ to agent $2$. The changes in the two weights for agent $1$ sum to $(v_1(h) - v_1(g)) + (v_1(g) - v_1(h)) = 0$. The changes for agent $2$ also cancel. Hence, both sums remain unchanged and therefore non-positive.

    The inequalities thus hold immediately after allocating the goods of round $r_0$. If cycle elimination is performed in either execution, its two positive envy-edge weights are replaced by their negatives. This decreases both weights and therefore preserves the inequalities. Consequently, \eqref{eq:I1} and \eqref{eq:I2} hold after round $r_0$ is completed.

    Moreover, cycle elimination makes the affected execution envy-free, ending the parallel phase. If the phase continues, neither execution reaches an envy-free state, and each has exactly one positive envy edge. These positive edges cannot point in the same direction, by \eqref{eq:I1} and \eqref{eq:I2}. Hence, the executions use opposite topological orders in round $r_0 + 1$.

    \noindent\textit{Induction step.} Consider a round $r > r_0$ within the parallel phase. Suppose that the lemma holds after round $r-1$ and that the phase continues to round $r$. Then, immediately before round $r$, both inequalities hold, and the two executions use opposite priority orders.

    The same two-case argument applies to the goods allocated in round $r$. If their assignments coincide, each envy-edge weight receives a non-positive contribution. If their assignments are opposite, the contributions to each sum cancel. Thus, both inequalities hold immediately after allocating the pair. Any subsequent cycle elimination only decreases the affected weights, so the inequalities also hold after round $r$ is completed.

    If the phase continues beyond round $r$, neither execution reaches an envy-free state, and each has exactly one positive envy edge. The inequalities again force these edges to point in opposite directions. Therefore, the executions use opposite topological orders in round $r + 1$. This completes the induction.
\end{proof}

If neither execution reaches another envy-free state, the inequalities hold at their final allocations. Adding them gives $W(E) + W(\bar{E}) \leq 0$, where $W(E)$ and $W(\bar{E})$ denote the cycle weights of the two final allocations. In particular, at least one of these allocations is envy-freeable for subjective valuations. This gives us the following switching property.

\begin{lemma}\label{lem:switching}
    Let $E$ be a continuation from an envy-free state $R$ that encounters no further envy-free state and ends at an allocation with $W(E) > 0$. Let $\bar{E}$ start from $R$ with the opposite order in the next round and then follow the usual rule. Then either
    \begin{enumerate}[label=\arabic*.]
        \item $\bar{E}$ reaches an envy-free state strictly later than $R$; or
        \item $\bar{E}$ reaches the end without another envy-free state, and its final allocation satisfies $W(\bar{E})<0$.
    \end{enumerate}
\end{lemma}

\begin{proof}
    Compare the executions in a parallel phase starting at $R$. Since $E$ never reaches another envy-free state, any later envy-free state that ends the phase must belong to $\bar{E}$. If neither execution reaches such a state, both reach the end and the inequality $W(E) + W(\bar{E}) \leq 0$ established above gives $W(\bar{E}) \leq -W(E) < 0$.
\end{proof}

\begin{proof}[Proof of Theorem~\ref{thm:two-agent-marketVal-efable}]
First, we show that our algorithm terminates in polynomial time. Whenever an execution $E$ ends with a positive cycle weight ($W(E) > 0$), we apply Lemma~\ref{lem:switching}. Therefore, after reversing the order at the last envy-free state in the execution $E$, the new execution either returns an envy-freeable allocation under subjective valuation or encounters a strictly later envy-free state. Recall that at most $k$ switching positions are possible. Each switch reverses the picking order in a round $r \in \{1, \ldots, k\}$. If the new execution is unsuccessful, its next switch must occur in a strictly later round. Thus at most $k$ switches can occur. Since every unsuccessful execution triggers a switch, the algorithm must terminate with a successful execution. Thus, the initial execution and at most $k$ subsequent reruns together simulate at most $O(k^2)$ rounds in total. Execution in each round takes polynomial time.

Every execution considered by our algorithm is a legal execution of the algorithm by \citet{Bu2024fair}. Thus, their sEF1 guarantee applies to the allocation returned by our procedure.

Now, we show that the returned allocation is sEF-able. The procedure terminates only at an allocation with $W(A) \leq 0$, which is envy-freeable under the subjective valuations by Theorem~\ref{thm:general-char}. Every allocation is market envy-freeable because market values are identical to all agents. Therefore, the returned allocation is sEF-able.
\end{proof}

\subsection{Non-Existence for Three Agents} \label{sec:3agentsMVimpos}

\begin{theorem}\label{thm:three-agent-market-impossibility}
There exists an SFDM instance with three agents, four goods, strictly positive subjective values, and market values in $\{1,2\}$ for which no allocation is both sEF1 and sEF-able.
\end{theorem}

\begin{proof}
Consider an example instance shown in Table~\ref{tab:non-three} containing three agents and four goods $M= \{g_1,g_2, g_3,g_4\}$. Their additive subjective valuations $v_1, v_2, v_3$ and the common additive market valuation $c$ are specified by
\begin{table}
\label{tab:non-three}
\[
\begin{array}{c|rrrr}
     & g_1 & g_2 & g_3 & g_4 \\ \hline
v_1  & 1 & 6 & 9 & 10 \\
v_2  & 1 & 2 & 1 & 6  \\
v_3  & 2 & 1 & 3 & 3  \\ \hline
c    & 2 & 2 & 2 & 1
\end{array}
\] 
\caption{Non-existence example of SFDM for three agents}
\end{table}
Suppose that a complete allocation $A = (A_1, A_2, A_3)$ is EF1 with respect to both the subjective valuations and the common market valuation, and is simultaneously envy-freeable.

Observe that the market EF1 implies that every agent receives at least one good. Hence, the bundle sizes are $2,1,1$. Moreover, the two-good bundle must contain $g_4$. Thus, only three types of partitioning are possible: 

\begin{center}
    $\big\{\{g_1,g_4\}, \{g_2\},\{g_3\}\big\}$, $\big\{\{g_1\},\{g_2,g_4\}, \{g_3\}\big\}$, $\big\{\{g_1\},\{g_2\}, \{g_3,g_4\} \big\}$.
\end{center}

By Theorem~\ref{thm:general-char}, envy-freeability under subjective valuations requires that $A$ maximizes utilitarian welfare among all permutations of its bundles. Table~\ref{tab:NonExistence} lists all $18$ allocations satisfying market EF1, grouped according to their underlying partition. Suppose $\operatorname{W}(A) = \sum_{i=1}^{3} v_i(A_i)$. Within each group, the unique maximum welfare is shown in bold. Every unhighlighted allocation admits a reassignment of its own bundles with strictly greater utilitarian welfare, and hence is not envy-freeable with respect to the individual valuations. Therefore, only the three highlighted allocations can satisfy both market EF1 and individual envy-freeability.

\begin{table}[]
    \centering
    \renewcommand{\arraystretch}{1.15}
    \[
\begin{array}{c|c|c|r}
A_1 & A_2 & A_3 & \operatorname{W}(A) \\ \hline
\{g_1,g_4\} & \{g_2\} & \{g_3\} & 16 \\
\{g_1,g_4\} & \{g_3\} & \{g_2\} & 13 \\
\{g_2\} & \{g_1,g_4\} & \{g_3\} & 16 \\
\{g_2\} & \{g_3\} & \{g_1,g_4\} & 12 \\
\{g_3\} & \{g_1,g_4\} & \{g_2\} & \mathbf{17} \\
\{g_3\} & \{g_2\} & \{g_1,g_4\} & 16 \\ \hline
\{g_1\} & \{g_2,g_4\} & \{g_3\} & 12 \\
\{g_1\} & \{g_3\} & \{g_2,g_4\} & 6 \\
\{g_2,g_4\} & \{g_1\} & \{g_3\} & \mathbf{20} \\
\{g_2,g_4\} & \{g_3\} & \{g_1\} & 19 \\
\{g_3\} & \{g_1\} & \{g_2,g_4\} & 14 \\
\{g_3\} & \{g_2,g_4\} & \{g_1\} & 19 \\ \hline
\{g_1\} & \{g_2\} & \{g_3,g_4\} & 9 \\
\{g_1\} & \{g_3,g_4\} & \{g_2\} & 9 \\
\{g_2\} & \{g_1\} & \{g_3,g_4\} & 13 \\
\{g_2\} & \{g_3,g_4\} & \{g_1\} & 15 \\
\{g_3,g_4\} & \{g_1\} & \{g_2\} & 21 \\
\{g_3,g_4\} & \{g_2\} & \{g_1\} & \mathbf{23} \\ \hline
\end{array}
\]
    \caption{All allocations for Example~\ref{tab:non-three}}
    \label{tab:NonExistence}
\end{table}

% \[
% \renewcommand{\arraystretch}{1.15}
% \begin{array}{c|c|c|r}
% A_1 & A_2 & A_3 & \operatorname{W}(A) \\ \hline
% \{g_1,g_4\} & \{g_2\} & \{g_3\} & 16 \\
% \{g_1,g_4\} & \{g_3\} & \{g_2\} & 13 \\
% \{g_2\} & \{g_1,g_4\} & \{g_3\} & 16 \\
% \{g_2\} & \{g_3\} & \{g_1,g_4\} & 12 \\
% \{g_3\} & \{g_1,g_4\} & \{g_2\} & \mathbf{17} \\
% \{g_3\} & \{g_2\} & \{g_1,g_4\} & 16 \\ \hline
% \{g_1\} & \{g_2,g_4\} & \{g_3\} & 12 \\
% \{g_1\} & \{g_3\} & \{g_2,g_4\} & 6 \\
% \{g_2,g_4\} & \{g_1\} & \{g_3\} & \mathbf{20} \\
% \{g_2,g_4\} & \{g_3\} & \{g_1\} & 19 \\
% \{g_3\} & \{g_1\} & \{g_2,g_4\} & 14 \\
% \{g_3\} & \{g_2,g_4\} & \{g_1\} & 19 \\ \hline
% \{g_1\} & \{g_2\} & \{g_3,g_4\} & 9 \\
% \{g_1\} & \{g_3,g_4\} & \{g_2\} & 9 \\
% \{g_2\} & \{g_1\} & \{g_3,g_4\} & 13 \\
% \{g_2\} & \{g_3,g_4\} & \{g_1\} & 15 \\
% \{g_3,g_4\} & \{g_1\} & \{g_2\} & 21 \\
% \{g_3,g_4\} & \{g_2\} & \{g_1\} & \mathbf{23} \\ \hline
% \end{array}
% \]

% Therefore, an allocation satisfying market EF1 and individual envy-freeability must be one of the following three assignments.
% \[
% \begin{array}{c|c|c|r}
% A_1 & A_2 & A_3 & \text{Welfare} \\ \hline
% \{g_3\}     & \{g_1,g_4\} & \{g_2\} & 17 \\
% \{g_2,g_4\} & \{g_1\}     & \{g_3\} & 20 \\
% \{g_3,g_4\} & \{g_2\}     & \{g_1\} & 23
% \end{array}
% \]
 However, each violates EF1 with respect to the individual valuations: 

\begin{enumerate}
\item For $(A_1,A_2,A_3)=(\{g_3\},\{g_1,g_4\},\{g_2\})$, agent $3$ values her own bundle at $v_3(g_2)=1$, whereas $\min\{v_3(g_1), v_3(g_4)\} = 2>1$. Thus, agent 3 EF1-envies agent 2.

\item For $(A_1,A_2,A_3)=(\{g_2,g_4\},\{g_1\},\{g_3\})$, agent $2$ values her own bundle at $v_2(g_1)=1$, whereas $\min\{v_2(g_2),v_2(g_4)\}=2>1$. Thus, agent 2 EF1-envies agent 1.

\item For $(A_1,A_2,A_3)=(\{g_3,g_4\},\{g_2\},\{g_1\})$, agent $3$ values her own bundle at $v_3(g_1)=2$, whereas $\min\{v_3(g_3),v_3(g_4)\}=3>2$. Thus, agent 3 EF1-envies agent 1.
\end{enumerate} 
This completes the proof.
\end{proof}

\section{sEF1 and sEF-able Allocation in SFDM for bivalued Subjective Valuations}\label{sec:bivaluedNew}

 The counterexample in Theorem~\ref{thm:three-agent-market-impossibility} shows that when subjective valuations are unrestricted, an allocation that is sEF1 as well as sEF-able need not exist. In this section, we prove that when the subjective valuations are {\em bivalued}, such allocations always exist.

The subjective valuations are \emph{bivalued} if there are constants $a>b\geq 0$ such that $v_i(g)\in\{a,b\}$ for every agent $i$ and good $g$. The market values $c(g) \geq 0$ for each good $g\in M$ are arbitrary numbers. Let $\delta=a-b$.
By adding a set $D$ of at most $n-1$ dummy goods, we assume that $|M|= kn$ for some integer $k \geq 1$. For every $g\in D$, set $v_i(g) = b$ for every $i\in N$, and $c(g)=0$. 

\subsection{Algorithm}

Our algorithm is inspired by the algorithm of \cite{Bu2024fair}. The first step of the algorithm involves sorting the goods by non-increasing market value and dividing the sorted list into consecutive chunks of $n$ goods each, allocating one chunk in each round. At the start of each round, we compute a topological ordering of the strict subjective envy graph $H_A$, which is acyclic by Claim~\ref{cl:noPositiveCycle}. 
Within each round, we construct a graph between agents and goods, with weights on edges, and compute a maximum-weight perfect matching that assigns exactly one good to each agent. Our choice of the weight function ensures that the matching maximizes total subjective utility and, among all such maximizers, lexicographically favors higher subjective values for agents that appear earlier in the topological order. After all the chunks are allocated, we remove the dummy goods to obtain the final allocation. 

 The pseudocode is given in Algorithm~\ref{alg:pbtmnew}. In each round, the priority order is a topological ordering of $H_A$, so an agent who envies another precedes her. We prove below that $G_A$ has no positive-weight cycle after every completed round. This implies that $H_A$ is acyclic, ensuring that a topological order always exists. Lemma~\ref{lem:pbtm-encoding} shows that the chosen edge weights implement both the subjective-welfare objective and the lexicographic priority rule through a single maximum-weight perfect matching computation.

\begin{algorithm}[t]
\caption{Simultaneously envy-freeable allocation for bivalued utilities and market values }
\label{alg:pbtmnew}
\KwIn{Agents $N$; set of goods $M$, $|M|=kn$, dummy goods $D \subseteq M$, $|D|\leq n-1$; $v_i(g)\in\{a,b\}$; $c(g)\geq 0$; $\forall g\in D~ \forall i~v_i(g)=b,c(g)=0$.} 
\DontPrintSemicolon

Sort $M$ by nonincreasing market value, placing real goods before dummy goods when tied\;

Partition the sorted list into consecutive chunks $M_1,\ldots,M_k$ of size $n$\;

Initialize $A_i\leftarrow\emptyset$ for every $i\in N$\;

\For{$r=1,\ldots,k$}{
  Construct $H_A$, with an arc $i\to j$ whenever $v_i(A_j)>v_i(A_i)$\;
  
  Choose a topological ordering $(i_1,\ldots,i_n)$ of $H_A$\;
  
  Construct the complete bipartite graph between $N$ and $M_r$. Give edge $(i_s,g)$ weight $\omega_r(i_s,g) = 2^{n-s}$ if $v_{i_s}(g) = a$, and weight $0$ otherwise\;
  Compute a maximum-weight perfect matching $\mu_r: N \to M_r$ under these weights\;

  \ForEach{$i\in N$}{
    $A_i\leftarrow A_i\cup\{\mu_r(i)\}$\;
  }
}
Set $\widehat A_i\leftarrow A_i\setminus D$ for every $i\in N$\;
\Return $\widehat A=(\widehat A_1,\ldots,\widehat A_n)$\;
\end{algorithm}

\subsection{Existence and Correctness}

\begin{theorem}\label{thm:bivalued}
For an SFDM instance with bivalued subjective valuations $v_i(g)\in \{a,b\}$ with $a>b\geq 0$ and an arbitrary market valuation $c(g)\geq 0$ for each good $g$, Algorithm~\ref{alg:pbtmnew} computes, in polynomial time, an allocation $\widehat{A}$ that is both sEF1 and sEF-able. 
\end{theorem}

The following claims together complete the proof. We use $g_{i,r} = \mu_r(i)$ for the good assigned to agent $i$ in round $r$, and $w_r(i,j)$ for the subjective envy-edge weight after that round.

\begin{claim}\label{cl:noPositiveCycle} The complete weighted envy graph has no positive-weight cycle after each round.
\end{claim}
    
\begin{proof}
     The proof is by induction on the number of rounds.
    
    Initially, $A$ is an empty allocation, so the claim trivially holds. Suppose the claim holds after round $r-1$. The strict envy graph is acyclic, since a directed cycle of strict envy would have strictly positive total weight. Hence, a topological ordering on $H_A$ exists. The graph in round $r$ is complete and bipartite with equal partition size, so it has a perfect matching. We show later in Lemma~\ref{lem:pbtm-encoding} that the chosen matching $\mu_r$ maximizes total subjective utility within the chunk.    
    Fix any directed cycle $C=(j_1,\ldots,j_t,j_1)$, where $j_{t+1}=j_1$. Its weight after round $r$ is $W_r(C) = \sum_{s=1}^{t} w_r(j_s,j_{s+1})$. Define this round's contribution to that weight by $\Delta_r(C) = \sum_{s=1}^{t} \bigl(v_{j_s}(g_{j_{s+1},r}) - v_{j_s}(g_{j_s,r})\bigr)$. Since $\mu_r$ maximizes total subjective utility within chunk $M_r$, we have $\Delta_r(C)\leq 0$.
    By additivity and the induction hypothesis, $W_r(C) = W_{r-1} (C) + \Delta_r(C) \leq 0$. 
    
    By Theorem~\ref{thm:general-char}, the partial allocation after every completed round is subjectively envy-freeable.
\end{proof}

\begin{claim}\label{cl:EdgeAtMostDelta} For each edge of $G_A$ after round $r$, we have $w_r(i,j) \leq \delta$ for all $i,j\in N$ and $r=0,\ldots,k$.
\end{claim}
        
\begin{proof}
    The proof is by induction on the number of rounds.

    The assertion holds at $r=0$. For the induction step, let an agent $i$ preceds an $j$ in round $r$, We first show that $v_i(g_{i,r}) \geq v_i(g_{j, r})$. Otherwise, exchanging their goods increases $i$'s utility by $\delta$ and decreases $j$'s utility by at most $\delta$. This either increases total subjective welfare or preserves it while improving the lexicographic objective, contradicting Lemma~\ref{lem:pbtm-encoding}. Therefore, $w_r(i,j) = w_{r-1}(i,j) + v_i(g_{j,r}) - v_i(g_{i,r}) \leq w_{r-1}(i,j) \leq \delta$. For the reverse edge, $w_{r-1}(j,i) \leq 0$; otherwise the strict envy graph would contain an arc $j\to i$, contradicting the topological order. Since any two item values differ by at most $\delta$, $w_r(j,i) = w_{r-1} (j,i) + v_j(g_{i,r}) - v_j(g_{j,r}) \leq \delta$. 
\end{proof}

The following claims together establish that the final allocation $\widehat{A}$ is both sEF1 and sEF-able after the removal of dummies.

\begin{claim}\label{cl:RemoveDummy} 
    Removing dummy goods preserves each cycle's total weight. Consequently, $\widehat{A}$ is subjectively envy-freeable.
\end{claim}

\begin{proof}
    Let $A$ be the allocation at the end of round $k$, and let $\widehat{A}_i = A_i \setminus D$ for every agent $i$. Denote the subjective envy graph of $\widehat{A}$ by $\widehat{G}$, with weights $\widehat{w}(i,j) = v_i(\widehat{A}_j) - v_i(\widehat{A}_i)$.  
        
    Every dummy is worth $b$ to every agent. Removing a dummy from an agent's bundle increases each outgoing envy-edge weight by $b$ and decreases each incoming envy-edge weight by $b$, considering edges to and from other agents. On any directed cycle containing that agent, these two changes cancel; all other cycles are unaffected. Therefore, removing the dummy goods preserves every cycle's total weight. Since $G_A$ has no positive-weight cycle, neither does $\widehat{G}$. Hence, $\widehat{A}$ is subjectively envy-freeable. 
\end{proof}

\begin{claim}\label{cl:AEF1Subjective} 
    $\widehat{A}$ is EF1 with respect to the subjective valuation.
\end{claim}

\begin{proof}
    To prove subjective EF1, fix agents $i,j$. We first note that since each agent receives at most one dummy, removing dummies increases any envy-edge weight by at most $b$. Using Claim~\ref{cl:EdgeAtMostDelta} above, we obtain $\widehat{w}(i,j) \leq w_k(i,j) + b \leq \delta + b = a$. If $\widehat{A}_j=\emptyset$, there is nothing to prove. If some $g\in\widehat{A}_j$ satisfies $v_i(g) = a$, then we have $v_i(\widehat{A}_j \setminus \{g\}) - v_i(\widehat{A}_i) = \widehat{w}(i,j) - a \leq 0$ (the last inequality follows because $\widehat{w}(i,j) \leq a$ as established above). Otherwise, every good in $\widehat{A}_j$ has value $b$ to $i$. The real bundle sizes are $k$ or $k-1$, so $|\widehat{A}_i| \geq| \widehat{A}_j| - 1$. For any $g \in \widehat{A}_j$, we have that $v_i(\widehat{A}_i) \geq b|\widehat{A}_i| \geq b(|\widehat{A}_j| - 1) = v_i(\widehat{A}_j \setminus \{g\})$. Thus, $\widehat{A}$ is EF1 for the subjective valuations.
\end{proof}

\begin{claim}\label{cl:AEF1Market} 
    $\widehat{A}$ is EF1 and envy-freeable under market valuation.
\end{claim}

\begin{proof}
    Because the chunks are sorted by market value, $c(g_{i,r}) \geq c(g_{j,r+1})$ for $r=1,\ldots,k-1$ and all agents $i,j$. Therefore, $c(A_i) \geq \sum_{r=1}^{k-1} c(g_{i,r}) \geq \sum_{r=2}^{k} c(g_{j,r}) = c(A_j \setminus \{g_{j,1}\})$. Removing the market-zero dummy goods preserves all market bundle values. If $g_{j,1}$ is real, it remains a valid EF1 removal witness in $\widehat{A}_j$. If it is a dummy, its market value is zero, and we already have $c(\widehat{A}_i) \geq c(\widehat{A}_j)$. Therefore, $\widehat{A}$ is market EF1. The envy-freeability for market values is immediate because market values are identical for all agents.
\end{proof}

Together with Lemma~\ref{lem:pbtm-encoding}, which establishes polynomial-time computability, these claims complete the proof of Theorem~\ref{thm:bivalued}.

\begin{lemma}\label{lem:pbtm-encoding}
For a fixed chunk $M_r$ and topological order, every maximum-weight perfect matching under the weights $\omega_r$ maximizes total subjective utility and, among all such maximizers, lexicographically maximizes the received subjective values in topological order. Consequently, Algorithm~\ref{alg:pbtmnew} runs in polynomial time.
\end{lemma}

\begin{proof}
    Fix a topological order $(i_1,\ldots,i_n)$. Assigning agent $i_s$ a good she values at $a$ contributes weight $2^{n-s}$, whereas assigning her a good she values at $b$ contributes weight zero. Let $\mu$ be any maximum-weight perfect matching under these weights. 

    \noindent\textit{Maximizing total subjective utility.} Consider the bipartite graph containing only edges $(i,g)$ for which $v_i(g) = a$. Let $\mu' \subseteq \mu$ represent the edges of $\mu$ restricted to this subgraph. We claim that $\mu'$ has maximum cardinality in this subgraph. 
        
    Otherwise, there exists an augmenting path with respect to $\mu'$. Augmenting along this path and matching the remaining goods to the remaining agents results in a perfect matching with strictly greater weight than $\mu$, a contradiction.  
    
    Thus, $\mu$ maximizes the number of agents receiving goods they value at $a$. This is equivalent to maximizing total subjective utility.

    \noindent\textit{Lexicographically maximizing subjective utilities.} Each perfect matching $\mu$ has an associated value-vector $(v_{i_1}(\mu(i_1)), \ldots, v_{i_n}(\mu(i_n)))$, written in the fixed topological order. 

    Let $\mu$ be any maximum-weight perfect matching under $\omega_r$. By the preceding argument, $\mu$ maximizes total subjective utility. Suppose another perfect matching $\mu'$ has a lexicographically larger value-vector, and let $s$ be the first differing position of the two vectors. Then $\mu'$ gives agent $i_s$ value $a$ instead of $b$, gaining weight $2^{n-s}$ while leaving earlier agents' contributions unchanged. This gain exceeds the maximum possible loss from later agents, since $\sum_{t=s+1}^{n} 2^{n-t} = 2^{n-s}-1$. This contradicts the optimality of $\mu$. 

    The $O(n^3)$ implementation of the Hungarian algorithm computes a maximum-weight perfect matching in a complete bipartite graph with $n$ vertices on each side \citep[Section~25.3]{CLRS2022-4th}. In our setting, each edge weight has at most $n$ bits. Hence, each matching computation takes $O(n^4)$ bit operations.
\end{proof}

\subsection{Subsidy Bound for the Computed Allocation}

\begin{proposition}\label{prop:bivalued-subsidy}
Let $c_{\max}=\max_{g\in M}c(g)$ and $\delta = a-b$. The allocation $\widehat A$ returned by Algorithm~\ref{alg:pbtmnew} can be made sEF with total subsidy at most $(n-1)\bigl((n-1)\delta + b + c_{\max}\bigr)$. If the number of real goods is divisible by $n$, no dummy goods are needed, and the bound improves to $(n-1)^2\delta + (n-1) c_{\max}$.
\end{proposition}

\begin{proof}
Let $A$ be the allocation before dummy goods are removed. Applying Claims~\ref{cl:noPositiveCycle} and ~\ref{cl:EdgeAtMostDelta} of Theorem~\ref{thm:bivalued} subjective envy graph $G_A$ has no positive-weight cycle, and every edge has a weight of at most $\delta$. 

For each agent $i$, let $p_i$ be the maximum weight of a directed walk starting at $i$. Since no cycle has positive weight, this maximum is attained by a simple path with at most $n-1$ edges. Thus, $0 \leq p_i \leq (n-1)\delta$. For any agents $i,j$, prefixing edge $(i,j)$ to a maximum-weight walk starting at $j$ gives $p_i \geq w_k(i,j)+p_j = v_i(A_j) - v_i(A_i) + p_j$. Rearranging, we get $v_i(A_i) + p_i \geq v_i(A_j) + p_j$. Hence, $p=(p_1,\ldots,p_n)$ makes $A$ subjectively envy-free with subsidies.

When removing the dummies, add $b$ to the subsidy of each agent whose bundle loses a dummy. Every dummy is worth $b$ to every agent, so all subsidized bundle values remain unchanged. Subtract the smallest resulting subjective payment from every agent's subjective payment. This preserves all payment differences and hence subjective envy-freeness. The payments remain nonnegative, and at least one becomes zero. Since each payment is at most $(n-1)\delta +b$, the total subjective subsidy is at most $(n-1)((n-1)\delta+b)$. If no dummy goods are added, the same argument gives a total subjective subsidy of at most $(n-1)^2\delta$.

For the market dimension, an agent holding a bundle of maximum market value needs no subsidy, so at most $n-1$ agents receive positive market subsidies. By market EF1, each subsidy is at most $c_{\max}$.
\end{proof}

\begin{remark}
Both bounds are tight for two agents, even with identical subjective valuations. For an odd number of goods, set $v_1(g) = v_2(g) = a$ and $c(g) = c_{\max}$. The output bundles differ by one good; thus, the minimum total subsidy is $a + c_{\max} = \delta + b + c_{\max}$. For an even number of goods, give one good a subjective value of $b$ and market value of zero, and all others a subjective value of $a$ and market value of $c_{\max}$. The output bundles have equal size and require a minimum total subsidy $\delta + c_{\max}$.
\end{remark}

\section{Subsidy Bounds for sEF-able Allocations}
\label{sec:SBEFable}

We establish subsidy bounds for sEF-able allocations in SFDM, assuming $0 \leq v_i(g) \leq 1$ for every agent $i$ and good $g$. We impose no additional sEF$c$ requirement but record the fairness guarantees of our constructions. Each bound gives the total subsidy over both dimensions.

\subsection{Unit Market Values}

\begin{proposition}\label{prop:sPROPUnitMV}
    If $c(g)=1$ for every good $g$, a complete sEF1 and sEF-able allocation with total subsidy at most $2(n-1)$ can be computed in polynomial time. This bound is tight in the worst case, even without requiring sEF1.
\end{proposition}

\begin{proof}
    Apply the iterated maximum-weight matching algorithm of \citet{brustle2020one} to the subjective valuations. It returns a balanced, subjectively EF1 allocation with a total subjective subsidy at most $n-1$. Since $c(A_i) = |A_i|$, market bundle values differ by at most one, so the allocation is also market EF1. Equalizing these market values requires at most one unit per agent, with at least one zero payment. Thus, the total subsidy is at most $2(n-1)$.

    For tightness, let $m = kn + 1$ for any integer $k \geq 1$, and give every good value one to every agent in both dimensions. Consider any complete allocation $A$, and let $s = \max_i |A_i|$. Since $m = kn + 1$, we have $s \geq k + 1$. 

    In either dimension, envy-freeness requires all subsidized bundle values to be equal. Hence, agents holding the largest bundles receive the smallest subsidy, which must be zero. Each agent $i$ therefore receives a subsidy of $s-|A_i|$. Thus, the minimum total subsidy in this dimension is $\sum_{i\in N}(s-|A_i|) = ns - m \geq n(k+1) - (kn + 1) = n-1$. Summing over both dimensions gives the lower bound $2(n-1)$.
\end{proof}

\subsection{Binary Market Values}
\label{subsec:BinaryMVUpper}

\begin{proposition}\label{prop:binaryMV-naive}
If $c(g)\in\{0,1\}$ for every good $g$, a complete allocation that is market EF1, subjectively EF2, and sEF-able with total subsidy at most $3(n-1)$ can be computed in polynomial time.
\end{proposition}

\begin{proof}
    Partition the goods into $M_0$ and $M_1$, where $M_t=\{g\in M:c(g)=t\}$ for $t\in\{0,1\}$. Apply the iterated maximum-weight matching algorithm of \citet{brustle2020one} separately to each partition, obtaining sub-allocations $A^0$ and $A^1$. Let the combined allocation for every agent $i$ be denoted by $A_i=A_i^0\cup A_i^1$. Each sub-allocation admits subjective subsidies totaling at most $n-1$. By additivity, the total subjective subsidy is at most $2(n-1)$. Moreover, subjective EF1 within each sub-allocation implies subjective EF2 for the combined allocation.

    For the market dimension, $c(A_i) = |A_i^1|$, since the goods in $M_0$ have market value zero. Since the allocation $A^1$ is balanced, market bundle values differ by at most one. Thus, $A$ is market EF1 and admits market subsidies totaling at most $n-1$, giving the claimed bound. The construction uses two polynomial-time matching procedures. 
\end{proof}

\begin{remark}
An sEF1 and sEF-able allocation need not exist for positive bivalued market values, even with three agents and four goods. To see this, consider the instance from Theorem~\ref{thm:three-agent-market-impossibility}; scale the subjective and market valuations by $1/10$ and $1/2$, respectively.
\end{remark}

\section{Subsidy Bounds for sPROP-able Allocations}\label{sec:sprop}

We now study the subsidy required to achieve simultaneous proportionality. Unlike sEF-able, which is a pairwise condition, sPROP-able is a per-agent condition: each agent only needs to reach her proportional share $v_i(M)_k/n$ in each dimension. This yields a closed-form expression for the minimum subsidy. 

\begin{proposition}\label{prop:prop-direct}
Every complete allocation $A$ is sPROP-able. The payment matrix $P^\ast$ with entries
\[
p^\ast_{i,k} = \max\Bigl\{0,\; \tfrac{1}{n}v_i(M)_k - v_i(A_i)_k\Bigr\}
\]
is componentwise minimum among all payment matrices $P$ for which $(A,P)$ is sPROP. Consequently, it minimizes the total subsidy with $\mathrm{sub}(P^\ast) = \sum_{i \in N} \sum_{k \in L} p^\ast_{i,k}$, and it can be computed in $O(nm\ell)$ time.
\end{proposition}

\begin{proof}
For each agent $i$ and dimension $k$, the sPROP constraints $v_i(A_i)_k + p_{i,k} \ge v_i(M)_k/n$ involve one payment variable each, and the smallest non-negative value satisfying the constraint is $p^\ast_{i,k}$. Computing all bundle values takes $O(nm\ell)$ time.
\end{proof}

For any sEF-able allocation, the minimum subsidy needed to achieve sPROP is at most that needed to achieve sEF. 

\begin{proposition}\label{prop:ef-implies-prop}
Every sEF subsidized allocation is also sPROP.
\end{proposition}

\begin{proof}
Let $(A, P)$ be an sEF subsidized allocation. For every agent $i$ and dimension $k$, averaging the envy-free inequalities over all $j\in N$ gives $v_i(A_i)_k + p_{i,k} \ge \frac{v_i(M)_k}{n} + \frac{1}{n}\sum_{j\in N} p_{j,k} \ge v_i(M)_k/n$. Thus, $(A,P)$ is sPROP.
\end{proof}

We next consider sPROP in the SFDM setting. For the remainder of this section, assume that $v_i(g) \leq 1$ and $c(g) \leq 1$ for every agent $i$ and good $g$. We first bound the subjective and market subsidies, respectively, and then derive bounds for unit and general market values.

\begin{lemma}\label{lem:rr}
Let $A$ be obtained by round-robin with picking order $1, 2, \dots, n$ for subjective valuations satisfying $0 \leq v_i(g) \leq 1$. Then $\frac{v_i(M)}{n} - v_i(A_i) \le \frac{i-1}{n}$ for every $i \in N$. Consequently,  the total subsidy is at most $\frac{n-1}{2}$. Moreover, $|A_i| \in \{\lfloor m/n \rfloor, \lceil m/n \rceil\}$ for all $i$.
\end{lemma}

\begin{proof}
    For $j > i$, agent $i$ picks before $j$ in every round, so $v_i(A_j) \le v_i(A_i)$. For $j < i$, the same comparison after removing $j$'s first good, if any, gives $v_i(A_j) \leq v_i(A_i) + 1$. Summing over $j \in N$ gives $v_i(M) \le n\, v_i(A_i) + (i-1)$, proving the first claim. The total subsidy is at most $\sum_{i=1}^n \frac{i-1}{n} = (n-1)/2$. The bundle-size claim follows because each full round assigns one good to each agent.
\end{proof}

\begin{lemma}\label{lem:balanced}
If $A$ satisfies $\max_{i \in N} c(A_i) - \min_{i \in N} c(A_i) \le 1$, then its minimum market subsidy is at most $n/4$. In particular, this holds whenever $A$ is market EF1.
\end{lemma}

\begin{proof}
    Let $s_i = c(A_i)$ and $\mu = \frac{1}{n}\sum_i s_i = \frac{c(M)}{n}$. Since $\sum_i (\mu - s_i) = 0$, the positive and negative deviations cancel.  Hence, the minimum market subsidy is $\sum_i \max\{0, \mu - s_i\} = \frac{1}{2}\sum_i |s_i - \mu|$. For numbers in an interval of length $1$, the mean absolute deviation is at most $\frac{1}{2}$ (as it is at most the standard deviation, which is at most $\frac{1}{2}$). Therefore, the sum is at most $\frac{n}{4}$. If $A$ is market EF1, then $c(A_j) - c(A_i) \leq 1$ for all $i,j\in N$, since removing at most one good from $A_j$ eliminates market envy and each good has market value at most $1$.
\end{proof}

\begin{theorem}
\label{thm:prop-unit}
For an SFDM instance with $c(g) = 1$ and $v_i(g) \leq 1$ for all $g \in M$, $i\in N$, an sPROP-able allocation with total subsidy at most $\frac{n-1}{2} + \frac{n}{4}$ can be computed in polynomial time.
\end{theorem}

\begin{proof}
 Run round-robin with respect to the subjective valuations $(v_i)_{i \in N}$. By Lemma~\ref{lem:rr}, the subsidy in the subjective dimension is at most $\frac{n-1}{2}$. Let $m = qn + r$ with $0 \le r < n$. By Lemma~\ref{lem:rr}, $r$ agents receive $q+1$ goods, and $n - r$ agents receive $q$ goods, each of the latter having a deficit $\frac{m}{n} - q = \frac{r}{n}$ in the market dimension. Hence, the market subsidy is $\frac{r(n-r)}{n} \le \frac{n}{4}$.
\end{proof}

The market bound $n/4$ is tight: if $n$ is even and $m = n/2$, then in every allocation at least $n/2$ agents receive no good and need a market subsidy of $\frac{1}{2}$ each. 

\begin{theorem}
\label{thm:prop-general}
For an SFDM instance with $0\leq c(g),v_i(g) \leq 1$ for all $g \in M$, $i\in N$, an sPROP-able allocation with total subsidy at most $(n-1) + \frac{n}{4}$ can be computed in polynomial time.
\end{theorem}

\begin{proof}
Let $A$ be a weak sEF1 allocation, i.e., EF1 with respect to both $(v_i)_{i \in N}$ and $c$, which can be computed in polynomial time~\cite{Bu2024fair,Barman2025FairDW}. For every $j\neq i$, subjective EF1 implies $v_i(A_j)-v_i(A_i)\leq 1$, since removing at most one good from $A_j$ eliminates the envy and each good has subjective value at most $1$. Therefore,
\[
\tfrac{1}{n}v_i(M) - v_i(A_i) = \tfrac{1}{n}\textstyle\sum_{j \in N} \bigl(v_i(A_j) - v_i(A_i)\bigr) \le \tfrac{n-1}{n},
\]
and the total subjective subsidy is at most $n-1$. In the market dimension, Lemma~\ref{lem:balanced} bounds the subsidy by $\frac{n}{4}$.
\end{proof}

Binary market values ($c(g) \in \{0,1\}$) are a special case of Theorem~\ref{thm:prop-general}.

\section{Concluding Remarks}\label{sec:conclusion}

We introduced \emph{subsidized fair division with market values} (SFDM), which incorporates subsidies \citep{halpern2019fair,brustle2020one} into the model of simultaneously fair allocation with market values \citep{Barman2025FairDW,Bu2024fair,kawase2025simultaneously}.

Several questions remain open. Does a simultaneously EF1 and envy-freeable allocation always exist for three-valued valuations? Is there a constant $c$ such that an allocation that is sEF$c$ and envy-freeable always exists? Regarding subsidy, a single dimension requires at most $n-1$ in total \citep{brustle2020one,lu2026optimal}. In SFDM, $2(n-1)$ is necessary, and we match it for unit market values. Whether our subsidy bounds for bivalued valuations and for general market values can be improved from quadratic to linear is open. Similarly, $n/4$ suffices for proportionality in a single dimension \citep{wu2023one}, and it is open whether our bound can be improved to $n/2$.

\section*{Acknowlegements} 
Part of the work was done when MAS was visiting Chennai Mathematical Institute. His visit was supported by ANRF/ARGM/2025/002769/MTR. PN is partly supported by ANRF/ARGM/2025/002769/MTR and a grant from Infosys Foundation. KR is partly supported by a grant from Infosys Foundation.

\section*{AI Disclosure}
All the results in the paper are produced by the authors. Claude Opus 5.5 was used in polishing the final writeup.
\bibliographystyle{abbrvnat}
\bibliography{arXiv/refs}
\end{document}